\documentclass[11pt, a4paper]{article}
\usepackage[a4paper, margin=2.2cm]{geometry}
\usepackage[T1]{fontenc}
\usepackage[utf8]{inputenc}
\usepackage[english]{babel}
\usepackage{lmodern}
\usepackage{amsmath}
\usepackage{amssymb}
\usepackage{booktabs}
\usepackage{array}
\usepackage{graphicx}
\usepackage{xcolor}
\usepackage{hyperref}
\usepackage{xurl}

\definecolor{accent}{RGB}{24, 78, 119}
\definecolor{muted}{RGB}{90, 100, 110}

\hypersetup{
    colorlinks=true,
    linkcolor=accent,
    citecolor=accent,
    urlcolor=accent
}

\title{\textbf{Universal 8 KB Codebooks for On-the-Fly Edge LLM Weight Synthesis}}
\author{
Mubarek Mohammed\\
\small Seattle, Washington, USA\\
\small \texttt{m.mubarek.per@gmail.com}
}
\date{December 2026}

\begin{document}
\maketitle
\footnote{Source code and experimental artifacts are available at \url{https://github.com/mmubarek/universal-8kb-llm-fpga}.}

\begin{abstract}
Single-batch autoregressive LLM decoding is severely memory-bandwidth bound, streaming gigabytes of weights from DRAM for one multiply-accumulate per byte. Trading DRAM bandwidth for on-chip weight synthesis fits FPGAs and edge processors, where decompressed weights stream transiently from a tiny on-chip lookup table (LUT) straight into compute units.

In this hardware-ML co-design study across Qwen2.5 (0.5B to 32B), we first show why common alternatives fail: cross-layer matrix regression collapses post-training (over 150,000 perplexity) due to inter-layer near-orthogonality, k-means indices are already 99.5

We then introduce Universal 8 KB INT8 Vector-GPTQ (P0), a pipeline that applies a multiplier-free Block-64 Walsh-Hadamard "shaker" to erase weight outliers and folds sign symmetry into an antipodal 12-bit code, letting a single 8 KB INT8 dictionary synthesize every layer across the entire Transformer. On Qwen2.5-3B-Instruct, P0 compresses Transformer blocks 5.32x to 994.2 MiB--fitting inside a single 1 GiB edge-FPGA LPDDR4 bank--while retaining 72.5

We validate P0 across three setups: (i) live Intel MAX 10 DE10-Lite FPGA silicon (0-LSB bit-exact across 2.62M weights, 2,481 LEs; standalone Agilex 5 projections up to 13.43 tok/s); (ii) an Apple M4 Mac Mini (16 GB) Metal GPU, achieving 72.47 tok/s on 3B decoding (4.33x over FP16) and projecting 32B inference in 10.91 GiB; and (iii) SystemVerilog RTL synthesis, where frozen-P0 + rsLoRA boosts pass rate 1.5x over FP16 (6/15 vs. 4/15) while improving WikiText-2 PPL (8.46 to 8.41).
\end{abstract}

\section{Introduction}
Running an LLM locally one word at a time is rarely limited by how fast a chip can multiply numbers; it is limited by how fast weights can travel from memory chips to the processor. Generating a single token in an FP16 3-billion-parameter (3B) model requires reading roughly \textbf{5.55 GB} of weights from off-chip memory just to run $\approx 5.55$ GFLOPs of matrix-vector math---an arithmetic intensity of roughly $1$ FLOP per byte. Compute units spend most of each token generation cycle idling for off-chip DRAM.

Rather than streaming full 16-bit weights out of slow external DRAM, imagine storing an \emph{8 KB shape dictionary} inside the chip's fastest local scratchpad (on-chip BRAM on an FPGA, Threadgroup SRAM on a GPU, or L1 data cache on a CPU). External DRAM then stores only short 12-bit ``pointers'' selecting groups of four weights from that dictionary. Decompressed weights live transiently on internal wires for one clock cycle and never return to external memory.

Wait---why would a single 8 KB dictionary work for 36 completely different Transformer layers? Raw weight matrices contain rare high-magnitude ``outlier'' channels and different layer scales that would destroy any small universal dictionary. Our key trick is a two-step equalizer: first, a multiplier-free Block-64 Walsh-Hadamard transform scrambles outliers evenly across neighboring weights like a mathematical shaker; second, normalizing each row reveals that \emph{every projection family in every layer looks like the same smooth 4D bell curve}. Exploiting antipodal ($\pm 1$) symmetry cuts the physical lookup table in half to \textbf{2,048 $\times$ 4 INT8 entries = 8 KB} while achieving 3.006 bits per weight (\textbf{5.32$\times$} compression). Building upon randomized Hadamard incoherence~\cite{tseng2024quip}, Cholesky Hessian error compensation~\cite{frantar2022gptq}, and lookup-table matrix multiplication~\cite{park2024lutgemm,wei2024tmac}, our core novelty is collapsing on-chip codebook storage to a single globally shared 8 KB INT8 dictionary across all Transformer layers and projection families, co-designed with fixed-stride 12-bit bursts and verified end-to-end across live FPGA silicon, Apple Metal Threadgroup SRAM, and compressed domain fine-tuning.

\subsection{Summary of Contributions}
\begin{enumerate}
    \item \textbf{Diagnosis of Failed Synthesis Hypotheses (Section~\ref{sec:neg}):} We quantify why cross-layer full-matrix regression (SVD, Chebyshev, PWL, Tile-Affine) fails post-training ($>150{,}000$ PPL) due to layer orthogonality, why 107M-parameter Regression-Aware Fine-Tuning (RAFT) overfits small calibration budgets, why k-means indices are already $99.5\%$ entropy-optimal (eliminating rANS/Huffman hardware), and why zero-shot structured MLP pruning collapses far sooner than 3-bit vector quantization.
    \item \textbf{Universal 8 KB INT8 Vector-GPTQ Architecture (Sections~\ref{sec:arch}--\ref{sec:3b}):} Combining Block-64 Walsh-Hadamard rotation, 1-bit antipodal sign folding, lazy-block Cholesky error feedback, and closed-form row-scale refitting enables a single 8 KB INT8 codebook to compress Qwen2.5-3B-Instruct \textbf{5.32$\times$ to 994.2 MiB} ($-1.0\%$ ARC-Easy, $+0.99$ PPL), beating per-family FP16 codebooks 14$\times$ larger in SRAM.
    \item \textbf{Live FPGA Silicon, Analytical Link Extrapolation, and 16 GB Apple Silicon Validation (Section~\ref{sec:sys}, Appendix~\ref{app:de10}):} We verify our RTL bit-exact (\texttt{0-LSB}) on a physical Intel MAX 10 DE10-Lite FPGA (2,481 LEs, 57.41 MHz, 30 MHz FT232H SPI at 3.34 MB/s), extrapolate 60 MHz FT245 Sync FIFO host uploads and standalone Agilex 5 DE25-Nano LPDDR4 inference (7.67--13.43 tok/s in 1 GiB RAM), and measure \textbf{72.47 tok/s} on a 16 GB Apple M4 Mac Mini (4.33$\times$ vs.\ FP16, plus 10.91 GiB / 6.74 tok/s projected for 32B).
    \item \textbf{Domain Specialization Under Compression (Section~\ref{sec:sft}):} On Verilator-and-Cocotb-2.0 SystemVerilog RTL generation (\texttt{Qwen2.5-Coder-3B-Instruct}), \texttt{P0} preserves capability zero-shot (\texttt{4--5/15} vs.\ \texttt{4/15} FP16), index-frozen codebook/scale tuning halves validation loss with zero RTL changes, and frozen-\texttt{P0} + rsLoRA achieves \textbf{\texttt{6/15} ($+50\%$ over FP16)} while reducing WikiText-2 PPL from 8.46 to 8.41.
\end{enumerate}

\section{Why Initial Synthesis Hypotheses Failed}
\label{sec:neg}
Documenting negative results prevents teams from building intricate FPGA hardware around mathematically broken compression schemes. We evaluated four natural ideas across Qwen2.5-0.5B, 1.5B, and 3B-Instruct~\cite{qwen2024qwen25}.

\subsection{Cross-Layer Full-Matrix Regression and Layer Orthogonality}
Our earliest hypothesis tried to synthesize each layer's weight matrix $W_j \in \mathbb{R}^{R \times C}$ ($j = 1, \dots, L$) on the fly from $m \ll L$ pinned ``basis'' matrices $D_1, \dots, D_m$:
\begin{equation}
    W_j \approx f(D_1, \dots, D_m; \theta_j) + R_j.
\end{equation}
Why did this fail? Think geometrically: suppose $L = 24$ unit-norm weight matrices point along mutually perpendicular axes in weight space. Any $m$-dimensional basis can capture at most $m/L$ of their squared energy, imposing a hard geometric error floor:
\begin{equation}
    \text{RelErr}_{\min} = \sqrt{\frac{L - m}{L}}.
\end{equation}
For $L=24$ and $m=4$, $\text{RelErr}_{\min} = \sqrt{20/24} = 0.913$. On Qwen2.5-0.5B, Linear SVD measured $0.898$ raw and $0.887$ even after Hungarian permutation alignment of SwiGLU neurons---proving that pretrained Transformer layers occupy nearly orthogonal subspaces. Adding nonlinear Chebyshev curves ($0.888$) or Piecewise Linear LUTs merely overfit noise. Even adding a 2-bit residual (\texttt{TileAffine(8,16) + 2-bit Res}) demanded 104.6 MB of on-chip SRAM (far above edge FPGA budgets) and still suffered 246.4 PPL, losing to a zero-SRAM 2-bit scalar baseline (72.8 PPL).

\subsection{Small-Dataset RAFT Overfitting}
When we unlocked the 104M-parameter basis bank plus 3M coefficients for Regression-Aware Fine-Tuning (RAFT) using Top-64 teacher logit distillation on 64 calibration sequences (16,384 tokens), training KL improved from 3.30 to 2.75, but held-out WikiText-2 test perplexity exploded from 246.4 to \textbf{516.0}. Adjusting tens of millions of continuous basis weights on small calibration sets memorizes calibration tokens instead of restoring general structure.

\subsection{Index Entropy Coding and Zero-Shot Structured Pruning}
Two follow-on hypotheses sought compression past $5.32\times$ on Qwen2.5-3B-Instruct:
\begin{itemize}
    \item \textbf{Lossless Entropy Coding (rANS / Huffman):} Counting all $\approx 694$M 12-bit codebook indices across 36 layers gave an exact Shannon entropy of \textbf{2.986 bits/weight} and a Canonical Huffman rate of \textbf{2.993 bits/weight} versus 3.000 bits/weight uncompressed ($0.2\%$--$0.5\%$ difference). Lloyd's k-means places dense centroids near the peak of the Gaussian and sparse centroids in the tails, so Voronoi cells are naturally equalized in frequency. Fixed-width 12-bit bursts are already $99.5\%$ entropy-optimal, sparing the FPGA any variable-length decoder stall.
    \item \textbf{Zero-Shot Bonsai-Style Structured Pruning:} Building on the gradient-free structured pruning formulation of Bonsai~\cite{dery2024bonsai}, removing 20\%--30\% of SwiGLU neurons (rounded to multiples of 64) with closed-form Least-Squares $W_{\text{down}}$ healing dropped FP16 ARC-Easy accuracy by $-21.5\%$ ($73.5\% \to 52.0\%$) even \emph{before} quantization. Modern 3B LLMs trained on 18T tokens~\cite{qwen2024qwen25} have little unused neuron capacity; without extensive post-pruning LoRA retraining, zero-shot pruning fares much worse than 3-bit vector quantization at equal memory size.
\end{itemize}

\begin{table}[htbp]
\centering
\resizebox{\textwidth}{!}{%
\begin{tabular}{@{}lrrrrr@{}}
\toprule
\textbf{Method (Qwen2.5-0.5B, MLP)} & \textbf{DRAM CR} & \textbf{SRAM} & \textbf{Rel Err} & \textbf{WikiText-2 PPL} & \textbf{KL Div} \\
\midrule
Baseline FP16 & 1.00$\times$ & 0 KB & 0.000 & 12.66 & 0.000 \\
1a. Linear SVD ($m=4$, raw) & 1,089,536$\times$ & 52.3 MB & 0.898 & 198,979.17 & 10.272 \\
2d. Tile-Affine ($m=8, T=16$) & 28.44$\times$ & 104.6 MB & 0.716 & 325,579.28 & 10.702 \\
4d. Tile-Affine(8,16) + 2b Res & 5.22$\times$ & 104.6 MB & 0.335 & 246.38 & 3.304 \\
CTRL. Pure 2-bit ($g=16$, 0 SRAM) & 4.00$\times$ & 0 KB & 0.335 & 72.78 & 2.288 \\
B1. RVQ No-Hadamard (2.0 b/W) & 7.95$\times$ & 12 KB & 0.332 & 1,927.30 & 5.763 \\
B2. RVQ + Hadamard (2.0 b/W) & 7.95$\times$ & 12 KB & 0.326 & 103.17 & 2.490 \\
\textbf{V3-2. Hadamard-VGPTQ (3.0 b/W)} & \textbf{5.31$\times$} & \textbf{48 KB} & \textbf{0.204} & \textbf{14.09} & \textbf{0.259} \\
V3-1. Hadamard-VGPTQ (4.0 b/W) & 3.99$\times$ & 12 KB & 0.129 & 13.20 & 0.206 \\
\bottomrule
\end{tabular}%
}
\caption{Ablation on Qwen2.5-0.5B contrasting cross-layer regression collapse against Hadamard rotation alone (\texttt{B1} $\to$ \texttt{B2}: $18.7\times$ PPL drop) and Vector-GPTQ (\texttt{V3-2}).}
\label{tab:05b}
\end{table}

\section{Universal 8 KB Vector-GPTQ Architecture}
\label{sec:arch}
Rather than sharing giant matrices across layers, our winning \texttt{P0} architecture shares a single \textbf{8 KB dictionary of 4-element shapes} across the entire network after equalizing outlier channels.

\subsection{Three-Stage Algorithm}

\paragraph{1. Block-64 Walsh-Hadamard ``Shaker'' (Multiplier-Free Outlier Spreading).}
Adapting randomized Walsh-Hadamard incoherence processing~\cite{tseng2024quip} to a fixed Block-64 multiplier-free FPGA butterfly, multiplying any matrix $W \in \mathbb{R}^{R \times C}$ on both sides by orthogonal transforms $Q_R = H_{64} S_R$ and $Q_C = H_{64} S_C$ (where $S_R, S_C$ are deterministic $\pm 1$ diagonal sign masks derived from a 32-bit layer seed and $H_{64}^T H_{64} = I$) leaves the mathematical function completely unchanged as long as inputs and outputs are rotated symmetrically:
\begin{equation}
    y = W x = Q_R^T \underbrace{(Q_R W Q_C^T)}_{W'} (Q_C x).
\end{equation}
\textit{Intuitive Example:} Suppose a 4-weight vector has one giant outlier: $v = [4, 0, 0, 0]$. Multiplying by $H_4$ redistributes that energy evenly into $[2, 2, 2, 2]$, halving the peak value with zero information loss. Across 64 channels ($H_{64}$), rare spikes blend into an almost textbook isotropic Gaussian. Hardware bonus: $H_{64}$ entries are only $\pm 1/8$, so the FPGA computes $H_{64} x$ using $64 \log_2(64) = 384$ additions/subtractions and a wired arithmetic right-shift by 3---\textbf{zero hardware multipliers}.

\paragraph{2. Universal 8 KB INT8 Dictionary with Antipodal Sign Folding.}
Unlike prior multi-codebook additive or high-dimensional lattice/trellis schemes~\cite{tseng2024quip,egiazarian2024aqlm,tseng2024qtip} that store per-layer codebooks or large lookup states, we normalize each rotated row by its root-mean-square scale $\sigma_r$ ($\tilde{W}'_r = W'_r / \sigma_r$), slice it into 4-element vectors ($d=4$), and share one single codebook across the entire Transformer. Because the rotated Gaussian is balanced symmetrically around zero ($+v$ and $-v$ are equally likely), we devote 1 bit of each 12-bit DRAM code to a sign flip $s_{r,g} \in \{-1, +1\}$ and 11 bits to select one of $K_{\text{phys}} = 2{,}048$ physical INT8 centroids $\mathcal{C} \in \mathbb{Z}_{8}^{2048 \times 4}$:
\begin{equation}
    \hat{w}_{r,g} = \sigma_r \cdot s_{r,g} \cdot \mathcal{C}[\text{idx}_{r,g}], \qquad K_{\text{eff}} = 2 \times 2{,}048 = 4{,}096.
\end{equation}
Physical on-chip memory is just $2{,}048 \times 4 \times 1\text{ byte} = \mathbf{8\text{ KB}}$, while off-chip weight cost is $12\text{ bits}/4 = 3.00\text{ bits/weight}$ (3.006 b/W or \textbf{5.32$\times$} DRAM compression including FP16 row scales $\sigma_r$).

\paragraph{3. Activation-Aware Vector-GPTQ and Closed-Form Row Scale Refit.}
Rounding every 4-weight group in isolation ignores which input channels carry strong activations. Extending GPTQ's Cholesky Hessian error feedback~\cite{frantar2022gptq} to 4D vector blocks, we collect the input covariance $H = \frac{1}{N} X^T X$ layer by layer, rotate it ($H' = Q_C H Q_C^T$), and factor $H'^{-1} = U^T U$ via upper Cholesky decomposition to nudge unquantized columns and cancel earlier quantization errors:
\begin{equation}
    W'_{:, >g} \leftarrow W'_{:, >g} - \left(E_g U_{g,g}^{-1}\right) U_{g, >g}, \qquad E_g = W'_g - \hat{W}'_g.
\end{equation}
Finally, vector k-means centroids naturally shrink slightly toward the origin; refitting each row's scale $\sigma_r^\star$ in closed form restores exact output variance at zero hardware cost:
\begin{equation}
    \sigma_r^\star = \frac{w'_r H' q_r^T}{q_r H' q_r^T}.
\end{equation}

\subsection{Fused Streaming Hardware Datapath}
\begin{figure}[htbp]
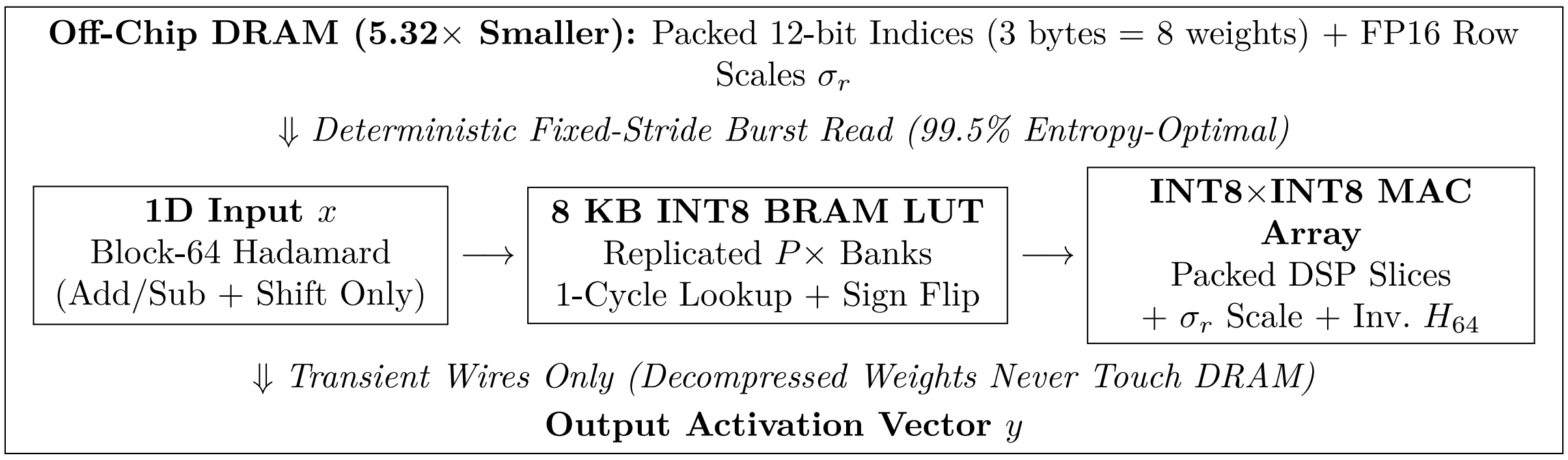

\centering
\fbox{\parbox{0.94\textwidth}{
\centering\small
\textbf{Off-Chip DRAM (5.32$\times$ Smaller):} Packed 12-bit Indices (3 bytes = 8 weights) + FP16 Row Scales $\sigma_r$\\[4pt]
$\Downarrow$ \textit{Deterministic Fixed-Stride Burst Read (99.5\% Entropy-Optimal)}\\[4pt]
\framebox{\parbox{0.24\textwidth}{\centering \textbf{1D Input $x$}\\Block-64 Hadamard\\(Add/Sub + Shift Only)}}
$\longrightarrow$
\framebox{\parbox{0.28\textwidth}{\centering \textbf{8 KB INT8 BRAM LUT}\\Replicated $P\times$ Banks\\1-Cycle Lookup + Sign Flip}}
$\longrightarrow$
\framebox{\parbox{0.26\textwidth}{\centering \textbf{INT8$\times$INT8 MAC Array}\\Packed DSP Slices\\+ $\sigma_r$ Scale + Inv.\ $H_{64}$}}
\\[4pt]
$\Downarrow$ \textit{Transient Wires Only (Decompressed Weights Never Touch DRAM)}\\[2pt]
\textbf{Output Activation Vector $y$}
}}
\caption{Fused FPGA streaming datapath for Universal 8 KB INT8 Vector-GPTQ (\texttt{P0}/\texttt{E4}).}
\label{fig:arch}
\end{figure}

Figure~\ref{fig:arch} sketches the streaming pipeline. Because the entire dictionary fits in 8 KB, an FPGA can stamp out $P$ parallel copies across independent BRAM banks so $4P$ INT8 weights arrive every single clock cycle with zero bank conflicts, multiplying compressed activations inline and discarding decompressed weights immediately after the MAC.

\section{Full-Transformer Scaling on Qwen2.5-3B-Instruct}
\label{sec:3b}
Table~\ref{tab:3b} evaluates full-Transformer quantization across all 36 layers and all 7 projection types (\texttt{q/k/v/o/gate/up/down\_proj}) on Qwen2.5-3B-Instruct using WikiText-2 sliding-window perplexity (16,384 test tokens, stride 256), Top-64 logit KL-divergence, and 200-question zero-shot ARC-Easy (\texttt{acc\_norm}). Notably, \texttt{P0} (single 8 KB INT8 dictionary) \emph{beats} a 112 KB per-family FP16 dictionary (\texttt{E3}) across every metric while shrinking SRAM $14\times$, because pooling samples across all 252 linear projection matrices (36 layers $\times$ 7 projection families) produces a cleaner global k-means estimate of the rotated 4D Gaussian, and INT8 centroids allow $2\times$ MAC packing in FPGA DSPs.

\begin{table}[htbp]
\centering
\resizebox{\textwidth}{!}{%
\begin{tabular}{@{}lrrrrrr@{}}
\toprule
\textbf{Experiment (Qwen2.5-3B-Instruct)} & \textbf{Block CR} & \textbf{DRAM (MB)} & \textbf{SRAM} & \textbf{PPL ($\Delta$)} & \textbf{ARC-Easy ($\Delta$)} & \textbf{KL} \\
\midrule
Baseline FP16 & 1.00$\times$ & 5,549.1 & 0 KB & 8.12 (0.00) & 73.5\% (0.0) & 0.000 \\
E2. Attn 4.0b + MLP 3.0b & 5.11$\times$ & 1,085.0 & 56 KB & 9.06 (+0.94) & \textbf{73.5\% (0.0)} & 0.150 \\
E3. Uniform 3.0b (Per-Fam FP16) & 5.32$\times$ & 1,042.5 & 112 KB & 9.18 (+1.06) & 66.0\% (-7.5) & 0.161 \\
E4. Uniform 3.0b (Universal INT12) & 5.32$\times$ & 1,042.5 & 12 KB & 9.16 (+1.04) & 72.5\% (-1.0) & 0.159 \\
\textbf{P0. Uniform 3.0b (Universal INT8)} & \textbf{5.32$\times$} & \textbf{1,042.5} & \textbf{8 KB} & \textbf{9.11 (+0.99)} & \textbf{72.5\% (-1.0)} & \textbf{0.159} \\
E6. Attn 4.0b + MLP 2.5b & 5.95$\times$ & 932.8 & 56 KB & 10.28 (+2.16) & 64.0\% (-9.5) & 0.217 \\
E7. Attn 3.0b + MLP 2.0b & 7.52$\times$ & 738.2 & 76 KB & 13.90 (+5.78) & 62.5\% (-11.0) & 0.366 \\
\midrule
P1. 20\% Uniform Prune (FP16 Ctrl) & 1.21$\times$ & 4,586.5 & 0 KB & 11.59 (+3.48) & 52.0\% (-21.5) & 0.126 \\
P4. 25\% Non-Unif Bonsai + P0 & 6.82$\times$ & 813.9 & 8 KB & 13.07 (+4.95) & 56.0\% (-17.5) & 0.201 \\
\bottomrule
\end{tabular}%
}
\caption{Full-Transformer results on Qwen2.5-3B-Instruct. Note that 1,042.5 decimal MB equals \textbf{994.2 MiB}, fitting inside a 1 GiB edge FPGA LPDDR4 bank.}
\label{tab:3b}
\end{table}

\section{Cross-Platform Validation, Edge Deployment, and Co-Design}
\label{sec:sys}

\subsection{From DE10-Lite Prototyping to Standalone Edge Deployment (DE25-Nano)}
Why does shrinking a 3B model into \textbf{994.2 MiB} matter practically? An edge FPGA SoC such as the \textbf{Terasic DE25-Nano} (Intel Agilex 5) pairs 1 GiB of FPGA-fabric LPDDR4 with 1 GiB of HPS LPDDR4. In FP16 (5.55 GB), Qwen2.5-3B cannot fit in memory at all; with \texttt{P0}, all 36 compressed Transformer blocks sit inside the dedicated 1 GiB FPGA LPDDR4 bank while INT8 embeddings (311 MB) and a 2k-context KV-cache (75 MB) reside in HPS LPDDR4. Because the weights live locally on-board, the FPGA operates \textbf{standalone at the edge} without cloud connectivity or streaming weights over USB.

During bring-up on a low-cost Intel MAX 10 \textbf{DE10-Lite} (which lacks LPDDR4 capacity for a full model and therefore emulates individual Qwen2.5-3B tiles), we verified an Adafruit FT232H USB-to-SPI link at 30 MHz (3.34 MB/s sustained index upload) and designed a drop-in 60 MHz FT245 Synchronous FIFO PHY (\texttt{ft245\_sync\_phy.sv}) for USB host-attached prototyping. Table~\ref{tab:links} summarizes how measured DE10-Lite SPI transfers extrapolate to USB Sync FIFO and standalone DE25-Nano LPDDR4 execution.

\begin{table}[htbp]
\centering
\resizebox{\textwidth}{!}{%
\begin{tabular}{@{}lrrrr@{}}
\toprule
\textbf{Interconnect / Platform} & \textbf{Bandwidth} & \textbf{48 KB Tile Upload} & \textbf{3B Token Rate} & \textbf{Role} \\
\midrule
FT232H SPI @ 30 MHz (Measured, DE10-Lite) & 3.34 MB/s & 14.72 ms & 0.003 tok/s$^\dagger$ & Lab silicon bring-up \\
FT245 Sync FIFO @ 60 MHz (Extrapolated) & 30--40 MB/s & $\approx$1.2--1.6 ms & 0.03--0.04 tok/s$^\dagger$ & Fast host tile streaming \\
DE25-Nano Dual LPDDR4 (Standalone FP16) & 8--14 GB/s & N/A & 1.44--2.52 tok/s$^\ddagger$ & Exceeds 2 GiB RAM \\
\textbf{DE25-Nano Dual LPDDR4 (Standalone P0)} & \textbf{8--14 GB/s} & \textbf{0 ms (resident)} & \textbf{7.67--13.43 tok/s} & \textbf{Offline edge inference} \\
\bottomrule
\end{tabular}%
}
\caption{Link and memory-hierarchy comparison. $^\dagger$Assumes streaming weights over USB every token; if weights are resident and only layer activations traverse the host link (288 KB/tok), link overhead drops below 10 ms/tok. $^\ddagger$Bandwidth ceiling only; FP16 exceeds 2 GiB total RAM.}
\label{tab:links}
\end{table}

\subsection{Empirical Apple M4 (16 GB Mac Mini) Metal GPU Validation}
Directly complementing GPU/CPU lookup-table engines such as LUT-GEMM~\cite{park2024lutgemm} and T-MAC~\cite{wei2024tmac}, the same 8 KB universal codebook fits permanently inside GPU shared memory (Threadgroup SRAM) and CPU L1 data caches with zero thrashing. To test this outside FPGAs, we wrote native Metal compute kernels via PyTorch 2.15.0 (\texttt{bench\_m4\_e4\_metal.py}) on a 16 GB Apple M4 Mac Mini (L1d = 128 KB/P-core, L2 = 16 MB) using cache-flushed $\ge 160$ MB buffer pools so measurements reflect true DRAM-to-SRAM bandwidth rather than cache hits.

First, Metal \texttt{P0} outputs matched DE10-Lite FPGA golden vectors to \textbf{0 LSB} on both \texttt{tile\_64x64} and \texttt{tile\_64x2048}, while Block-64 FWHT added just 3.29--4.52 $\mu$s per token. Second, pinning the 8 KB dictionary inside Metal Threadgroup SRAM outperformed both FP16 (up to \textbf{4.65$\times$}) and custom group-64 INT4 dequantization (up to \textbf{1.29$\times$}) on large 32B projections (Table~\ref{tab:m4}). Across all 36 layers of Qwen2.5-3B resident simultaneously (994.2 MiB), \texttt{P0} reached \textbf{72.47 tok/s} (13.80 ms/tok, \textbf{4.33$\times$} over FP16's 16.72 tok/s and $+11\%$ over hardware L1 caching at 65.32 tok/s). Extrapolating per-projection measurements to Qwen2.5-32B shrinks Transformer blocks from 58.12 GiB (FP16) to \textbf{10.91 GiB}---fitting inside a 16 GB machine with $\sim$5.1 GiB free at a projected \textbf{6.74 tok/s}.

\begin{table}[htbp]
\centering
\resizebox{\textwidth}{!}{%
\begin{tabular}{@{}lrrrrrr@{}}
\toprule
\textbf{Projection ($R \times C$)} & \textbf{FP16 ($\mu$s)} & \textbf{INT4 $g=64$ ($\mu$s)} & \textbf{P0 L1 ($\mu$s)} & \textbf{P0 TG ($\mu$s)} & \textbf{vs.\ FP16} & \textbf{vs.\ INT4} \\
\midrule
3B \texttt{q\_proj} ($2048\times 2048$) & 107.61 & 37.35 & 49.34 & 43.62 & 2.47$\times$ & 0.86$\times$ \\
3B \texttt{gate\_proj} ($11008\times 2048$) & 510.99 & 131.11 & 153.78 & 194.11 & 3.32$\times$ & 0.85$\times$ \\
3B \texttt{down\_proj} ($2048\times 11008$) & 482.55 & 140.84 & 171.30 & 147.77 & 3.27$\times$ & 0.95$\times$ \\
32B \texttt{q\_proj} ($5120\times 5120$) & 550.34 & 159.08 & 154.71 & 169.09 & \textbf{3.56$\times$} & \textbf{1.03$\times$} \\
32B \texttt{gate\_proj} ($27648\times 5120$) & 2,679.11 & 729.39 & 725.02 & 675.24 & \textbf{3.97$\times$} & \textbf{1.08$\times$} \\
\textbf{32B \texttt{down\_proj} ($5120\times 27648$)} & 2,690.54 & 748.91 & 720.31 & \textbf{579.05} & \textbf{4.65$\times$} & \textbf{1.29$\times$} \\
\bottomrule
\end{tabular}%
}
\caption{Cache-flushed Apple M4 Metal single-token projection latency ($\ge 160$ MB pool). Pinning the 8 KB dictionary in Threadgroup SRAM (\texttt{P0 TG}) beats both FP16 and INT4 on 32B layers.}
\label{tab:m4}
\end{table}

\subsection{Domain Specialization Under P0 Compression: SystemVerilog RTL Case Study}
\label{sec:sft}
Edge accelerators often run specialized models rather than raw chat checkpoints. To verify whether \texttt{P0} preserves fine-grained reasoning and supports downstream Supervised Fine-Tuning (SFT), we compressed \texttt{Qwen2.5-Coder-3B-Instruct} (5.323$\times$, $1{,}042.5$ MB, 8 KB INT8 codebook) and evaluated two adaptation strategies on a 15-task SystemVerilog RTL suite scored in Docker by Verilator lint + Cocotb 2.0 functional simulation:
\begin{itemize}
    \item \textbf{Option A (Index-Frozen Codebook + Row-Scale SFT, Zero RTL Changes):} All 12-bit DRAM indices stay frozen; only the shared 8 KB codebook (via a Straight-Through Estimator~\cite{bengio2013ste}) and per-row FP16 scales ($1.04$M parameters total, $0.03\%$ of the model) are tuned on domain data using chunked frozen-\texttt{lm\_head} cross-entropy (11.46 GB peak VRAM on NVIDIA L4).
    \item \textbf{Option B (Frozen-\texttt{P0} + rsLoRA SFT):} Extending quantized-base adapter tuning~\cite{dettmers2023qlora}, all \texttt{P0} components remain frozen while rank-32 rsLoRA adapters~\cite{hu2022lora,kalajdzievski2023rslora} ($59.87$M parameters) adapt projections to the HDL domain (11.78 GB peak VRAM).
\end{itemize}

\begin{table}[htbp]
\centering
\resizebox{\textwidth}{!}{%
\begin{tabular}{@{}lrrrrrr@{}}
\toprule
\textbf{Variant (\texttt{Qwen2.5-Coder-3B})} & \textbf{Block DRAM} & \textbf{WT-2 PPL} & \textbf{Val Loss} & \textbf{RTL Pass} & \textbf{E / M / H} & \textbf{Format / Lint} \\
\midrule
FP16 Base & 5,549.1 MB & \textbf{7.79} & --- & 4/15 & 4/5 / 0/5 / 0/5 & 14/15 / 12/15 \\
\texttt{P0} Zero-Shot (Run 1 / Run 2) & \textbf{1,042.5 MB} & 8.46--8.47 & 0.332--0.342 & \textbf{4--5/15} & 3--4/5 / 1/5 / 0/5 & \textbf{15/15} / 9--11/15 \\
Option A: \texttt{P0} + CB/Scale SFT & \textbf{1,042.5 MB} & 13.34$^\star$ & 0.155 & 4/15 & 3/5 / 0/5 / \textbf{1/5} & \textbf{15/15} / 9/15 \\
\textbf{Option B: \texttt{P0} + rsLoRA SFT} & 1,042.5 MB + LoRA & \textbf{8.41} & \textbf{0.123} & \textbf{6/15} & \textbf{3/5 / 2/5 / 1/5} & \textbf{15/15} / 10/15 \\
\bottomrule
\end{tabular}%
}
\caption{Capability preservation and SFT under 5.32$\times$ compression. $^\star$Training the single shared 8 KB codebook at \texttt{lr=5e-4} induced a step-15 loss spike (8.86) before converging to 0.155 val loss, diagnosing the need for decoupled codebook learning rates ($\le 5\times 10^{-5}$).}
\label{tab:sft}
\end{table}

Three insights emerge from Table~\ref{tab:sft}: (1) \textbf{\texttt{P0} preserves coding capability zero-shot}, matching or edging FP16 (4--5/15, solving \texttt{rtl\_pwm\_gen8}) at $+0.67$--$0.68$ PPL; (2) \textbf{Option A unlocks Hard synthesis (\texttt{rtl\_up\_down\_counter8})} with zero DRAM growth and zero RTL edits, while revealing an important optimization pitfall---shifting one shared 8 KB entry simultaneously perturbs all 252 linear projections (36 layers $\times$ 7 projection families), requiring smaller learning rates on $\mathcal{C}$ than on $\sigma_r$; and (3) \textbf{Option B (\texttt{P0} + rsLoRA)} achieves \textbf{6/15 passed tasks} ($+50\%$ over FP16, solving both medium tasks \texttt{rtl\_edge\_detector}, \texttt{rtl\_pwm\_gen8} and hard \texttt{rtl\_up\_down\_counter8}) while \emph{lowering} WikiText-2 PPL (8.46 $\to$ 8.41, zero catastrophic forgetting).

\section{Related Work}
Scalar PTQ methods such as GPTQ~\cite{frantar2022gptq} and AWQ~\cite{lin2024awq} excel at 4 bits via Hessian compensation and activation-aware scaling. Sub-4-bit methods---QuIP\#~\cite{tseng2024quip}, AQLM~\cite{egiazarian2024aqlm}, and QTIP~\cite{tseng2024qtip}---combine Hadamard incoherence with lattice or additive codebooks; our contribution tailors this lineage to \textbf{single-cycle universal 8 KB INT8 BRAM lookup} shared globally across all layers and projection families for edge FPGAs. On quantized fine-tuning, our Option B complements QLoRA~\cite{dettmers2023qlora} by showing rsLoRA~\cite{kalajdzievski2023rslora} pairs cleanly with a frozen Hadamard-VQ base, while our pruning ablation confirms Bonsai's~\cite{dery2024bonsai} observation that recovery tuning is indispensable on heavily pretrained models~\cite{qwen2024qwen25}. Finally, LUT-GEMM~\cite{park2024lutgemm} and T-MAC~\cite{wei2024tmac} validate lookup-table GEMM on GPUs and CPUs, motivating our Apple M4 Metal Threadgroup SRAM evaluation.

\section{Conclusion and Future Work}
This work demonstrates that trading off-chip memory bandwidth for on-chip weight synthesis is practical on resource-constrained edge hardware when weight geometry is properly equalized. First, our negative results show why full-matrix cross-layer regression collapses under layer orthogonality, why variable-length index entropy coding offers $<0.5\%$ gain over fixed-width bursts, and why zero-shot dense pruning trails 3-bit vector quantization. Second, combining a multiplier-free Block-64 Walsh-Hadamard rotation with antipodal sign-bit folding and Hessian error feedback collapses global codebook storage to \textbf{a single shared 8 KB INT8 dictionary} (\texttt{P0}), shrinking Qwen2.5-3B-Instruct \textbf{5.32$\times$ to 994.2 MiB} ($-1.0\%$ ARC-Easy) so the entire model fits in a single 1 GiB edge-FPGA LPDDR4 bank. Finally, end-to-end validation proves \texttt{0-LSB} bit-exact arithmetic on live Intel MAX 10 DE10-Lite silicon, \textbf{72.47 tok/s} resident 3B decoding (\textbf{4.33$\times$} vs.\ FP16) on a 16 GB Apple M4 Mac Mini, and \textbf{6/15} SystemVerilog RTL specialization (\textbf{1.5$\times$} over FP16) when pairing frozen \texttt{P0} weights with rsLoRA.

\subsection*{Future Directions}
\begin{enumerate}
    \item \textbf{Decoupled-LR Option A Distillation:} Using separate learning rates ($\approx 5\times 10^{-5}$ on the shared 8 KB codebook vs.\ $2\times 10^{-4}$ on per-row scales) plus logit distillation to improve general PPL with zero extra DRAM bytes.
    \item \textbf{Multi-Bank DE10-Lite Scaling \& Overlapped Prefetch:} Hiding the 3-cycle index BRAM fetch inside our LUT pipeline ($+37\%$ free cycles speedup) and replicating the 8 KB BRAM across $P=1,2,4$ parallel MAC lanes on DE10-Lite alongside physical 60 MHz FT245 Sync FIFO bring-up.
    \item \textbf{End-to-End Agilex 5 DE25-Nano Deployment:} Porting the multi-bank kernel to dual-LPDDR4 DE25-Nano for full standalone 7.67--13.43 tok/s edge execution.
    \item \textbf{Per-Element Orthant Sign Folding (1 KB SRAM / 2.5 b/W 8D):} Folding all per-element signs into explicit sign bits restricts the BRAM LUT to positive orthants, shrinking the codebook $8\times$ to \textbf{1 KB} and reaching 2.50 b/W ($\approx 829$ MiB for 3B).
\end{enumerate}

\appendix
\section{Live DE10-Lite Silicon Verification and Quartus Post-P\&R Results}
\label{app:de10}
Before deploying on DE25-Nano, we synthesized, simulated, and ran the cycle-accurate \texttt{P0} datapath on an Intel MAX 10 \textbf{DE10-Lite} (\texttt{10M50DAF484C7G}: 50K LEs, 182 M9Ks, 288 9-bit DSPs). Real Qwen2.5-3B Layer-0 \texttt{q\_proj} golden vectors (\texttt{tile\_64x64} and \texttt{tile\_64x2048}) were generated by \texttt{e4\_golden\_vectors.py} and verified across three stages:

\begin{enumerate}
    \item \textbf{Verilator 5.040 (\texttt{-Wall}, 0 Warnings):} Self-checking testbenches verified \texttt{0-LSB} bit-exactness for Block-64 FWHT roundtrip, standalone core tiles (\texttt{tile\_64x64}: 1,600 cycles; \texttt{tile\_64x2048}: 45,248 cycles), and full 30 MHz SPI pin-level bursts (8,192 B codebook readback with 0 errors).
    \item \textbf{Quartus Prime Lite 25.1 Post-P\&R Fit:} Table~\ref{tab:quartus} reports resource utilization and timing closure: only \textbf{5\% of LEs (2,481)} and \textbf{3\% of DSPs (8)} are used, with clean positive setup slack on both clocks ($F_{\max} = 57.41$ MHz vs.\ 50 MHz core, $90.35$ MHz vs.\ 30 MHz SPI).
    \item \textbf{Live Silicon SPI Sweep \& 20-Tile Stress Run:} Over an Adafruit FT232H bridge at 1, 6, 15, and \textbf{30 MHz}, live hardware returned \texttt{CHIP\_ID = 0xDE10E401} and \textbf{0-LSB match} on every run (Table~\ref{tab:silicon}), measuring \textbf{2.41 ms} for the one-time 8 KB codebook load, \textbf{14.72 ms} (3.34 MB/s) for 48 KB packed index upload, and \textbf{45,248 cycles} ($905.0\,\mu$s @ 50 MHz) compute latency. Across 20 distinct random seeds ($2{,}621{,}440$ synthesized weights, $1{,}280$ \texttt{INT32} outputs), \texttt{max\_lsb\_diff} was identically \textbf{0}.
\end{enumerate}

\begin{table}[htbp]
\centering
\resizebox{\textwidth}{!}{%
\begin{tabular}{@{}lrrl@{}}
\toprule
\textbf{Quartus Metric (\texttt{de10\_lite\_e4\_top})} & \textbf{Measured} & \textbf{Capacity / Req.} & \textbf{Notes} \\
\midrule
Total Logic Elements & \textbf{2,481} (5\%) & 49,760 & Dedicated registers: 1,632 \\
M9K BRAM Blocks / Memory Bits & \textbf{76} (42\%) / 618,496 & 182 / 1,677,312 & All 5 memories inferred as M9K (8 cb + 64 idx) \\
Embedded 9-bit DSP Elements & \textbf{8} (3\%) & 288 & 4 parallel INT8$\times$INT8 MACs/cycle \\
\texttt{clk\_50} $F_{\max}$ (85$^\circ$C / 0$^\circ$C) & \textbf{57.41 / 62.79 MHz} & 50.00 MHz & Setup slack \textbf{+2.581 ns}, TNS 0.000 \\
\texttt{spi\_sck} $F_{\max}$ (85$^\circ$C / 0$^\circ$C) & \textbf{90.35 / 96.97 MHz} & 30.00 MHz & Setup slack \textbf{+22.265 ns}, Hold +0.341 ns \\
\bottomrule
\end{tabular}%
}
\caption{Post-place-and-route resource utilization and timing on Intel MAX 10 DE10-Lite.}
\label{tab:quartus}
\end{table}

\begin{table}[htbp]
\centering
\resizebox{\textwidth}{!}{%
\begin{tabular}{@{}lrrrrrl@{}}
\toprule
\textbf{Tile / Sweep Condition} & \textbf{Idx Size} & \textbf{CB Load} & \textbf{Idx Upload} & \textbf{Core Cycles} & \textbf{Compute} & \textbf{Accuracy} \\
\midrule
Qwen2.5-3B \texttt{64$\times$64} @ 30 MHz & 1.5 KB & 2.4 ms & 0.40 ms (3.81 MB/s) & 1,600 & 32.0 $\mu$s & \textbf{0-LSB PASS} \\
Qwen2.5-3B \texttt{64$\times$2048} @ 1 MHz & 48.0 KB & 62.78 ms & 397.65 ms (0.12 MB/s) & 45,248 & 905.0 $\mu$s & \textbf{0-LSB PASS} \\
Qwen2.5-3B \texttt{64$\times$2048} @ 15 MHz & 48.0 KB & 4.45 ms & 27.73 ms (1.77 MB/s) & 45,248 & 905.0 $\mu$s & \textbf{0-LSB PASS} \\
\textbf{Qwen2.5-3B \texttt{64$\times$2048} @ 30 MHz} & \textbf{48.0 KB} & \textbf{2.41 ms} & \textbf{14.72 ms (3.34 MB/s)} & \textbf{45,248} & \textbf{905.0 $\mu$s} & \textbf{0-LSB PASS} \\
Synthetic \texttt{256$\times$512} @ 30 MHz & 48.0 KB & 2.4 ms & 14.72 ms (3.34 MB/s) & 45,824 & 916.5 $\mu$s & \textbf{0-LSB PASS} \\
20$\times$ Seed Stress (\texttt{64$\times$2048}) & 960 KB total & 2.47 ms med & 3.34 MB/s med & 45,248 & 0 variance & \textbf{0-LSB PASS} \\
\bottomrule
\end{tabular}%
}
\caption{Live Intel MAX 10 DE10-Lite silicon measurements via FT232H SPI (\texttt{IR\_ID = 0xDE10E401}).}
\label{tab:silicon}
\end{table}

\end{document}